\documentclass[lettersize,journal]{IEEEtran}
\usepackage{amsmath,amsfonts}
\usepackage{algorithmic}
\usepackage{algorithm}
\usepackage{array}
\usepackage{booktabs}
\usepackage[caption=false,font=normalsize,labelfont=sf,textfont=sf]{subfig}
\usepackage{textcomp}
\usepackage{stfloats}
\usepackage{float}
\usepackage{url}
\usepackage{verbatim}
\usepackage{graphicx}
\usepackage{cite}
\usepackage{bm}  
\usepackage{svg}
\usepackage[utf8]{inputenc}
\usepackage{cleveref}  
\crefname{figure}{Fig.}{Figs.}
\Crefname{figure}{Fig.}{Figs.}
\crefname{table}{Table}{Tables}
\Crefname{table}{Table}{Tables}
\crefname{section}{Sec.}{Secs.}
\Crefname{section}{Section}{Sections}
\crefname{subsection}{Sec.}{Secs.}
\Crefname{subsection}{Section}{Sections}
\crefformat{equation}{#2(#1)#3}
\Crefformat{equation}{Equation~#2(#1)#3}
\crefrangeformat{equation}{#3(#1)#4 to~#5(#2)#6}
\crefmultiformat{equation}{#2(#1)#3}{ and~#2(#1)#3}{, #2(#1)#3}{, and~#2(#1)#3}
\DeclareUnicodeCharacter{2212}{\ensuremath{-}}

\begin{document}

\title{A Novel Approach to Optimize Frequency Synthesizers for Quantum Computers}

\author{Marvin Jaeger,~\IEEEmembership{Graduate Student Member,~IEEE}, Simon Schulz, Bartosz Tegowski,\\ 
		and Alexander Koelpin,~\IEEEmembership{Fellow,~IEEE}
\thanks{Manuscript received XXX XX, 202X; revised XXX XX, 202X; accepted XXX XX, 202X. 
		Date of publication XXX XX, 202X; date of current version XXX XX, 202X. This work is part of the Hamburg Quantum Computing (HQC) project, where the required technologies for the implementation of a quantum computer are developed. The project is co-financed by ERDF and Fonds of the Hamburg Ministry of Science, Research, Equalities and Districts (BWFGB). (Corresponding author: Marvin Jaeger.)}
\thanks{Marvin Jaeger, Simon Schulz, Bartosz Tegowski, and Alexander Koelpin are with the 
		Institute of High-Frequency Technology, Hamburg University of Technology, 21073 Hamburg, 
		Germany (e-mail: marvin.jaeger@tuhh.de).}
\thanks{Digital Object Identifier XX.XXXX/TMTT.2026.XXXXXXX}}

\markboth{{ }}%
{Shell \MakeLowercase{\textit{et al.}}: A Sample Article Using IEEEtran.cls for IEEE Journals}


\maketitle

\begin{abstract}
	Local oscillators (LOs) are an integral part of the signal generation chain of microwave-driven 
	quantum computers, where they are used to upconvert the baseband pulses to the qubit excitation frequency. 
	However, the LO adds phase noise to the signal, which reduces the quantum gate fidelity. Current 
	design recommendations therefore aim to minimize the phase noise as far as possible, or to stay 
	below a defined phase noise limit, using conventional microwave design methods. This increases 
	costs and, as this work shows, is not optimal for operating quantum computers. Instead of 
	minimizing the phase noise, this work proposes an optimization method that shapes the phase noise for optimal 
	gate fidelity, considering the qubit filter functions resulting from the pulse form. For this 
	purpose, the phase-locked loop (PLL) parameters of an integer-N synthesizer are optimized with the qubit infidelity as the objective function, both for a single pulse duration and for ranges of pulse durations, and for combinations of identity and drive pulses. The analysis predicts that this method reduces the infidelity by up to a decade compared to conventional RF-based optimization. Measurements of a modular LO with interchangeable loop filters validate the phase noise model and the stability of the optimized designs, and the infidelity calculated from the measured phase noise confirms the predicted improvement.
\end{abstract}


\section{Introduction}
\IEEEPARstart{M}{icrowave}-controlled quantum computers (QCs) generate their drive signals either directly 
in a higher Nyquist zone of the DAC \cite{PureDACQCS} or via an up-conversion stage \cite{Qick}, \cite{GEMIC25}. 
Using higher Nyquist zones introduces additional attenuation, which depends on the signal frequency relative to the sample rate. An up-conversion stage, consisting of a mixer driven by a local oscillator (LO), allows the DAC to operate in the first Nyquist zone. However, the LO adds phase noise to the signal, which reduces the quantum gate fidelity and the coherence time \cite{PhaseNoise_on_qb}. Level and shape of this phase noise depend on the LO architecture and the component quality. A phase-locked loop (PLL) architecture generally reduces the phase noise in the vicinity of the carrier frequency.

The influence of phase noise on the qubit fidelity depends on the phase noise itself and on the frequency-dependent 
noise sensitivity dictated by the drive sequence \cite{PhaseNoise_on_qb}. The literature shows that the noise influence 
is reduced for higher Rabi frequencies \cite{Fast_noise_on_qb}. However, the achievable Rabi frequencies depend on the 
qubit technology \cite{MicrowaveQC2}, which makes phase noise more relevant for technologies with low Rabi frequencies, 
such as microwave-driven trapped-ion qubits \cite{IonTrappEleqtron}.

Another way to increase the fidelity is to alter the pulse shape, or to cascade several pulses that sum up to the 
intended operation. Inverting the polarity of the drive during the pulse shapes the qubit filter function and cancels 
low-frequency noise \cite{PhaseNoise_on_qb}.

Several LO solutions for room-temperature and cryogenic QC control have been presented. Gong et al. \cite{gong_CT_pll} 
presented a PLL with a dynamic-amplifier-based phase detector for operation at 4.2\,K and 10\,GHz. Its phase noise is 
designed to stay below a limit derived from a target fidelity, which is approximated by a polynomial with two coefficients. 
Xiao et al. \cite{xiao_CT_fPLL} presented a cryogenic fractional-N charge-pump (CP) PLL covering 0.1 to 44\,GHz with an automatic bleed-current calibration. Saad-Aldine et al. \cite{saad_aldine_CT_pll} presented a {fractional-N} CP-PLL in 22\,nm operating down to 6\,K at 2.28 to 2.68\,GHz, which serves as the carrier source of a near-field microwave controller for $^9\mathrm{Be}^+$ trapped-ion qubits. The loop bandwidth of about 1\,MHz was chosen as a trade-off between VCO noise suppression and in-band noise, and the design is evaluated by RMS jitter and figure of merit rather than by its effect on 
the gate fidelity. In contrast, a room-temperature printed circuit board (PCB) design with a charge-pump integer-N PLL was presented in \cite{GEMIC26_1}. 
It was optimized with classical design methods that minimize the integrated phase noise \cite{gardner2005phaselock}, and its qubit fidelity impact was evaluated by calculations.

To the authors' best knowledge, all existing implementations were designed with classical methods and evaluated against quantum computing requirements only beforehand or afterwards. In contrast, this paper presents a novel method that optimizes the PLL parameters to minimize the qubit infidelity, which serves as the loss function. Furthermore, we show that a combined solution for drive and identity pulses and different Rabi frequency ranges can be found as a trade-off, which slightly reduces the fidelity of the individual pulse but increases the average fidelity over the pulse types. This can be seen as a combination of pulse shaping and phase noise shaping.

The remainder of this paper is organized as follows. \Cref{sec:phasenoise} introduces the influence of phase noise on qubit gate fidelity and the qubit filter functions of the pulse shapes. \Cref{sec:lo} describes the integer-N frequency synthesizer, its phase noise model, and the classical design procedure. \Cref{sec:optimization} presents the proposed optimization method with the fidelity-based loss function. \Cref{sec:validation} validates the method by simulation and measurement, first for parameters optimized for single pulse shapes and then for combined pulse shapes. \Cref{sec:conclusion} concludes the paper.

\section{Phase Noise on Qubits}\label{sec:phasenoise}
Quantum algorithms are executed on qubits, which are realized, for example, by the energy levels of trapped 
ions, superconducting circuits, or spin systems. The state of a qubit is  generally defined as \cite{lapierre2021introduction}
\begin{equation}
	\lvert\psi\rangle = \underbrace{\cos\!\left(\frac{\theta}{2}\right)}_{\alpha}\,\lvert0\rangle + \underbrace{e^{\mathrm{j}\varphi}\sin\!\left(\frac{\theta}{2}\right)}_{\beta}\,\lvert1\rangle,
	\label{eq:qubitstate}
\end{equation}
where $\theta \in [0,\pi]$ is the polar angle and $\varphi \in [0,2\pi)$ the azimuthal angle on the Bloch sphere. A quantum gate transforms the state as
\begin{equation}
	\lvert\psi'\rangle = U\lvert\psi\rangle,
\end{equation}
where $U$ is the unitary operator of the gate and $\lvert\psi'\rangle$ the resulting state. The quality of a gate 
is described by the fidelity $F$ between the ideal operator $U_\mathrm{ideal}$ and the operator $U$ that is actually executed and defined as \cite{qubitFidelity}
\begin{equation}
	F = \frac{1}{d^2}\left|\mathrm{Tr}\!\left(U_\mathrm{ideal}^{H} U\right)\right|^2,
\end{equation}
where $\mathrm{Tr}(\cdot)$ is the trace and $d$ is the dimension of the Hilbert space ($d=2$ for a single qubit).

In contrast to classical computers, where gates are realized by electrical circuits, a quantum gate is defined by the drive signal
\begin{equation}
	s_\mathrm{single}(t) = A\cdot p(t)\cdot\cos\!\left(2\pi f_e t + \varphi(t)\right),
\end{equation}
where $A$ is the amplitude, $p(t)$ is the pulse envelope, $f_e$ is the excitation frequency, and $\varphi(t)$ is the phase. 
An error in each of these terms affects the qubit differently \cite{qubitFidelity}. The influence of the oscillator 
is twofold: a static frequency offset, which can be compensated by adjusting the frequency of the generated signal, 
and phase noise, which depends on the hardware and design of the oscillator. The influence of the phase noise on 
the gate fidelity is given in \cite{PhaseNoise_on_qb} as
\begin{equation}
	\mathcal{F}_{\tilde{\phi}} = \frac{1}{2}\left(1+e^{-\mathcal{X}(\tau)}\right)
	\label{eq:Fphi}
\end{equation}
where $\mathcal{X}(\tau)$ can be obtained from the error integral \cite{PhaseNoise_on_qb}
\begin{equation}
	\mathcal{X}(\tau) = \int_{0}^{\infty} \mathcal{L}(f_0)\, \underbrace{\sum_{l\in\{y,z\}} G_{z,l}(2\pi f_0, \tau)}_{F_z(2\pi f_0,\,\tau)} \, \mathrm{d}f_0,
	\label{eq:error_integral}
\end{equation}
with $\mathcal{L}(f_0)$ being the linear scaled, single-sideband phase noise of the LO, $\tau$ being the pulse duration, and $f_0$ is the offset frequency. $G_{z,l}$ represent the qubit spatial components of the qubit filter function for each pulse. The qubit filter function is a system representation of the phase noise influence of the oscillator on the qubit state during the applied pulse sequence.

\begin{figure}[t!]
	\centering
	\footnotesize
	\includesvg[width=\linewidth]{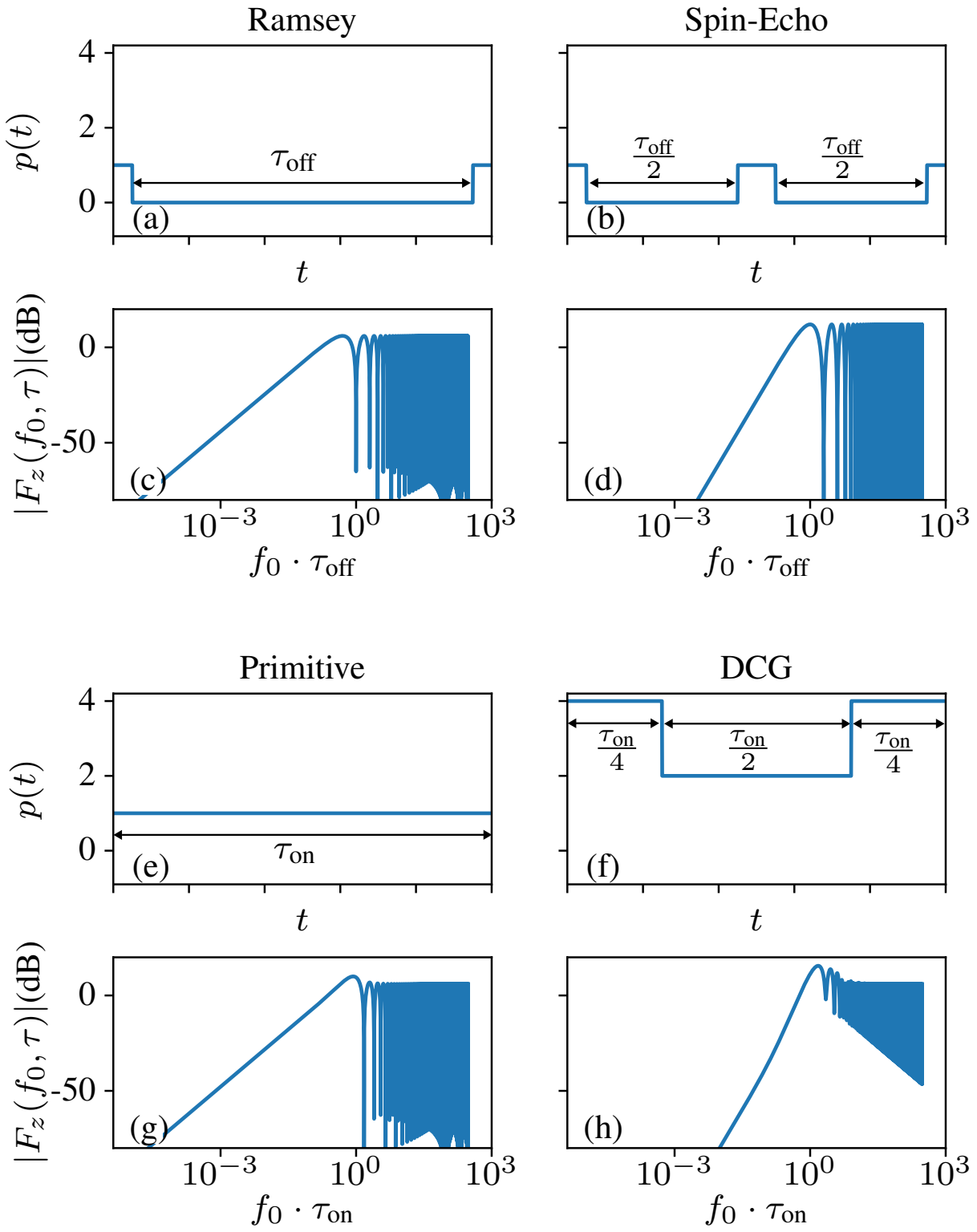}
	\caption{Pulse shapes in the time and frequency domain. (a), (c) Ramsey, (b), (d) spin echo, (e), (g) primitive, (f), (h) DCG. Adapted from \cite{GEMIC26_1}.}
	\label{fig:pulses}
\end{figure}

Different qubit technologies use different pulse shapes. Following our previous work \cite{GEMIC26_1}, we consider two identity operations, whose net effect on the qubit is the identity operator, and two drive operations, which manipulate the qubit state by a $\pi$-rotation in $\theta$:
\begin{itemize}
	\item {Ramsey pulse (identity):} The qubit evolves freely for the time $\tau_\textit{off}$ between two $\pi/2$ 
		rotations, as shown in \cref{fig:pulses}(a). Its one-dimensional filter function is
		\begin{equation}
		 	G_{z,z}(\omega_0) = 4\sin^2\!\left(\frac{\omega_0\tau_\textit{off}}{2}\right),
		\end{equation}
	where $\omega_0$ is the offset angular frequency. \cref{fig:pulses}(c) shows the filter function.
	\item {Spin-echo pulse (identity):} The sequence \cite{spinecho} applies a $\pi$-rotation after a delay of $\tau_\textit{off}/2$, see \cref{fig:pulses}(b). A $\pi/2$-rotation before and after this 
		sequence completes the identity operation, but is not considered in the filter function. The 
		$\pi$-rotation inverts the phase, which causes low frequency phase errors picked up during the
		first $\tau_\textit{off}/2$ delay to be canceled out during the second. The filter function is
		\begin{equation}
			G_{z,z}(\omega_0) =  16\sin^4\!\left(\frac{\omega_0\tau_\textit{off}}{4}\right).
		\end{equation}
	and shown in \cref{fig:pulses}(d).
	\item {Primitive pulse (drive):} The primitive pulse is a constant excitation for the time 
		$\tau_\mathrm{on}$, as shown in \cref{fig:pulses}(e). During the excitation, the phase noise 
		of the LO deviates the driven phase and therefore dephases the qubit. \Cref{fig:pulses}(g) 
		shows the filter function, which is given by
		\begin{subequations}
			\begin{align}
				G_{z,y}(\omega_0) &= \left|\frac{j\Omega\omega_0}{\omega_0^2 - \Omega^2}\left(e^{j\omega_0\tau_\textit{on}} + 1\right)\right|^2, \\
				G_{z,z}(\omega_0) &= \left|\frac{\omega_0^2}{\omega_0^2 - \Omega^2}\left(e^{j\omega_0\tau_\textit{on}} + 1\right)\right|^2,
			\end{align}
		\end{subequations}
		where $\Omega$ is the Rabi frequency.
	
	\item {Dynamically corrected gate (DCG) (drive):} The DCG \cite{DWG} is depicted in 
		\cref{fig:pulses}(f). It consists of three $\pi$-segments that result in a net rotation of $\pi$. 
		The first and the last segment are executed with a four times stronger amplitude than the primitive 
		pulse for a duration of $\tau_\mathrm{on}/4$, and the middle segment with a twice as strong amplitude 
		for a duration of $\tau_\mathrm{on}/2$. Due to the higher Rabi frequency, the frequency response is 
		increased compared to the primitive pulse, as shown in \cref{fig:pulses}(h). The filter functions 
		are given in \cref{eq:Gzy} and \cref{eq:Gzz}.
\end{itemize}

\begin{figure*}[t!]
	\normalsize
	\begin{subequations}
		\begin{align}
			G_{z,y}(\omega_0) &= \left|\frac{j4\pi\omega_0\tau_\textit{on} e^{j\omega_0\tau_\textit{on}/2}\left[\left(\tau_\textit{on}^2\omega_0^2 + 8\pi^2\right)\cos\left(\frac{\omega_0\tau_\textit{on}}{4}\right) + 2\left(\tau_\textit{on}^2\omega_0^2 - 4\pi^2\right)\cos\left(\frac{\omega_0\tau_\textit{on}}{2}\right)\right]}{\tau_\textit{on}^4\omega_0^4 - 20\pi^2\tau_\textit{on}^2\omega_0^2 + 64\pi^4}\right|^2 \label{eq:Gzy} \\
			G_{z,z}(\omega_0) &= \left|\frac{2\tau_\textit{on}^2\omega_0^2 e^{j\omega_0\tau_\textit{on}/2}\left[12\pi^2\cos\left(\frac{\omega_0\tau_\textit{on}}{4}\right) + \left(\tau_\textit{on}^2\omega_0^2 - 4\pi^2\right)\cos\left(\frac{\omega_0\tau_\textit{on}}{2}\right)\right]}{\tau_\textit{on}^4\omega_0^4 - 20\pi^2\tau_\textit{on}^2\omega_0^2 + 64\pi^4}\right|^2 \label{eq:Gzz}
		\end{align}
	\end{subequations}
	\hrulefill
	\vspace*{4pt}
\end{figure*}

\begin{figure}[t!]
	\centering
	\includegraphics[width=\linewidth]{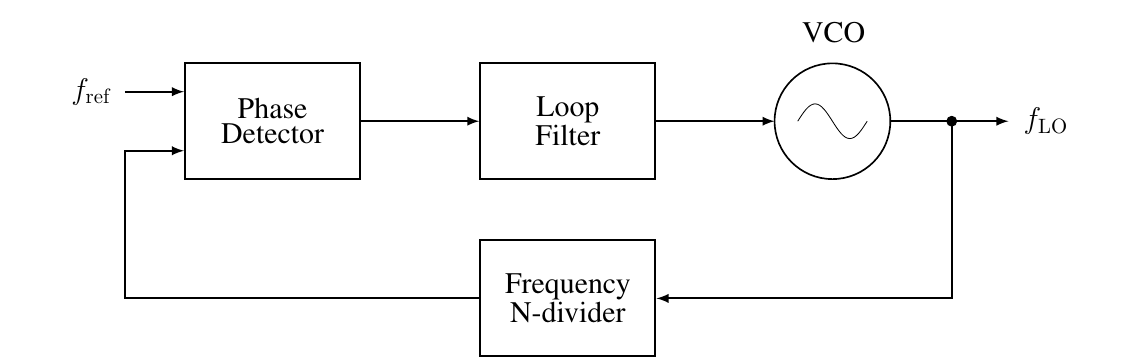}
	\caption{Schematic overview of an integer-N synthesizer.}
	\label{fig:pll}
\end{figure}

The pulses can be grouped into simple pulses (Ramsey and primitive) and advanced pulses (spin echo and DCG), each group containing one identity and one drive pulse. The simple pulses have similar cutoff frequencies due to their plain on/off timing, and both are more sensitive to fast phase fluctuations than their advanced counterparts.

\section{Local Oscillator}\label{sec:lo}
The LO is used to upconvert the baseband signal to the excitation frequency $f_e = f_\mathrm{LO} \pm f_\mathrm{IF}$ and 
adds phase noise $\varphi(t)$ to it. A frequency synthesizer based on a phase-locked loop (PLL) is well suited 
for this task, because it offers flexibility in the available output frequencies and lower phase noise than a 
free-running VCO. In this work, an integer-N synthesizer serves as an exemplary architecture for the proposed 
method. \Cref{fig:pll} shows its schematic. 

The VCO output signal is divided by $N$ and fed into a phase detector (PD), where it is compared to a reference signal of equal frequency. Based on the phase difference, the PD steers the charge pump to source or sink a constant current for a time proportional to the phase difference. Those current pulses are then filtered in a loop filter, which results in the VCO tune voltage that pulls the VCO into the direction in which both signals going into the PD have no frequency difference and a constant phase relation.

\begin{figure}[t!]
	\centering
	\scriptsize
	\includesvg[width=\linewidth]{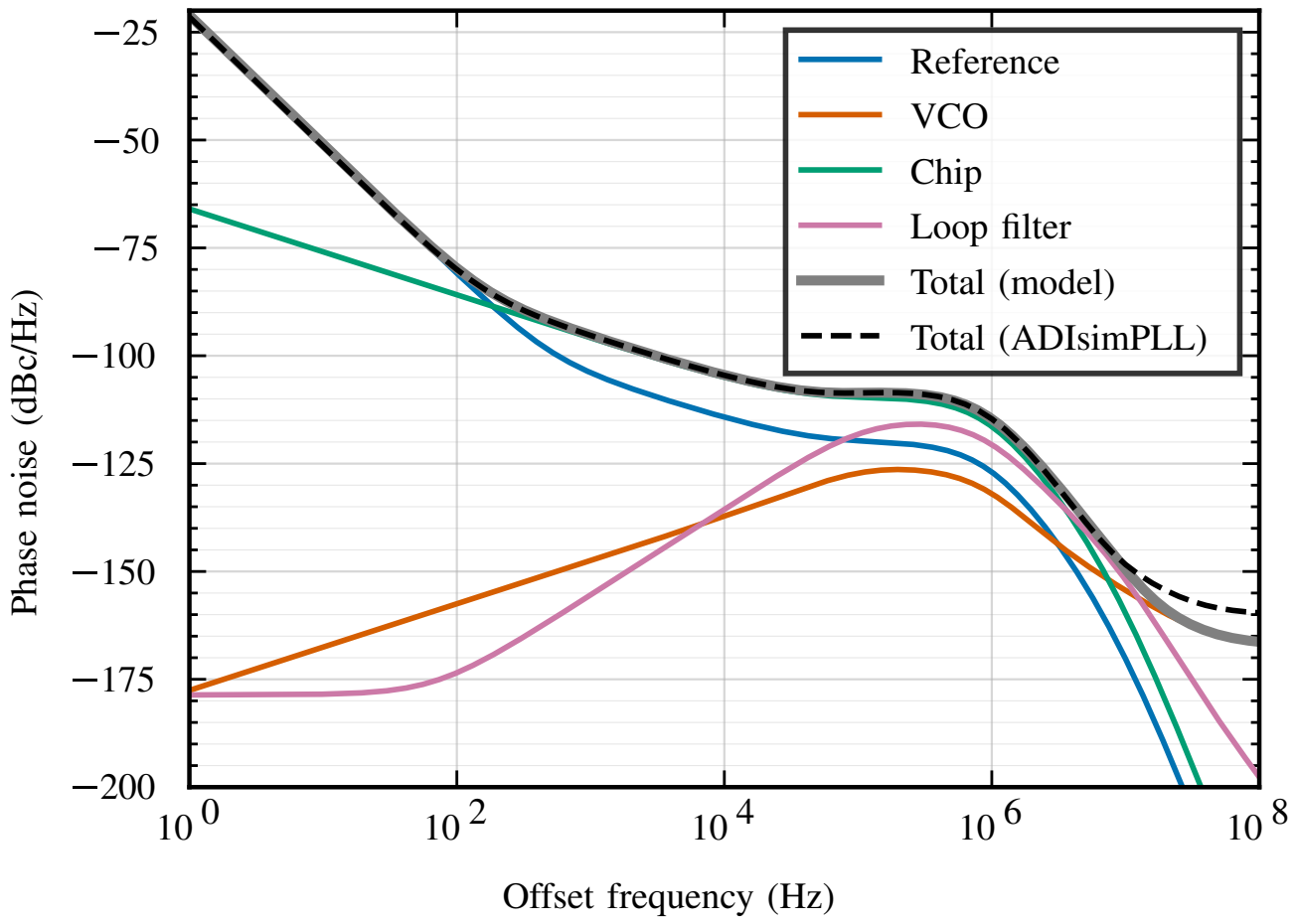}
	\caption{Phase noise contribution of the specific phase noises.}
	\label{fig:pn_theory}
\end{figure}

The phase noise at the output is composed of the contributions of the individual components, as shown in 
\cref{fig:pn_theory}. At low offset frequencies, the noise of the reference path dominates. Well above the loop bandwidth, the VCO is the primary noise contributor. The transition between both regions is set by the PLL parameters, namely the poles and the zero of the loop filter, which define the loop bandwidth. 
The divider ratio $N$ defines the output frequency and, at the same time, the multiplication of the reference 
noise. The output phase noise is given by
\begin{equation}
	\begin{aligned}
		\mathcal{L}_{\mathrm{out}}(f_0) = {}& \left|H_{\mathrm{LP}}(f_0)\right|^2 \left[\mathrm{N}^2 \mathcal{L}_{\mathrm{ref}}(f_0) + \mathcal{L}_{\mathrm{chip}}(f_0)\right] \\
		&+ \left|H_{\mathrm{HP}}(f_0)\right|^2 \mathcal{L}_{\mathrm{VCO}}(f_0) \\
		&+ \left(\frac{K_\mathrm{VCO}}{2\pi f_0}\right)^2 \left|H_{\mathrm{HP}}(f_0)\right|^2 \mathcal{L}_{\mathrm{LF}}(f_0),
	\end{aligned}
	\label{eq:Lout}
\end{equation}
where $\mathcal{L}_\mathrm{ref}$ is the phase noise of the reference oscillator, 
$\mathcal{L}_\mathrm{chip}$ is the noise of the PLL chip (phase detector, charge pump, and dividers), 
$\mathcal{L}_{\mathrm{LF}}$ is the voltage noise power spectral density of the loop filter at the 
VCO tuning input, and $\mathcal{L}_\mathrm{VCO}$ is the free-running phase noise of the VCO. 
All phase noise densities are single-sideband and on a linear scale. The VCO converts the 
tuning voltage noise into phase noise with the gain $K_\mathrm{VCO}/(2\pi f)$. The closed-loop 
low-pass and high-pass transfer functions are
\begin{equation}
	H_{\mathrm{LP}}(s) = \frac{G_\mathrm{ol}(s)}{1 + G_\mathrm{ol}(s)}, \qquad
	H_{\mathrm{HP}}(s) = \frac{1}{1 + G_\mathrm{ol}(s)},
	\label{eq:HLP}
\end{equation}
with the open-loop gain
\begin{equation}
	G_\mathrm{ol}(s) = \frac{K_\mathrm{PD}\, F_\mathrm{LF}(s)\, K_\mathrm{VCO}}{s\, N},
	\label{eq:HHP}
\end{equation}
where $K_\mathrm{PD}$ is the phase detector gain, $F_\mathrm{LF}(s)$ is the transfer function 
of the loop filter, and $K_\mathrm{VCO}$ is the VCO tuning sensitivity in $\mathrm{rad/(s\,V)}$. 
The factor $N^2$ in \cref{eq:Lout} accounts for the phase multiplication inherent to frequency 
synthesis and raises the in-band reference noise by $20\log_{10}(N)$.

The classical design of a PLL from existing components proceeds as follows. First, the frequency 
range is defined and a suitable VCO, PLL chip and reference oscillator are selected. Next, the loop 
bandwidth is selected as the intersection between the open-loop VCO noise and the scaled reference
noise plus the chip noise. Based on that, the loop filter and charge pump current are designed 
so that the loop implements the target bandwidth and phase margin. 

\section{Optimization}\label{sec:optimization}
In quantum computing, the relevant figure of merit is the gate fidelity \cref{eq:Fphi} rather than the phase noise itself. The two are related through the error integral \cref{eq:error_integral}, in which the phase 
noise is weighted by the filter function of the pulse. Phase noise at offset frequencies where the 
filter function is small therefore has little influence on the fidelity, while phase noise where it 
is large dominates the error. The PLL parameters are thus optimized with the infidelity as the objective, 
instead of minimizing the integrated phase noise. The loop bandwidth and phase margin are thus not
fixed anymore, but become optimizable as well, giving the optimization additional degrees of freedom.

The PLL design is described by the parameter vector
\begin{equation}
	\mathbf{x} = \begin{bmatrix} \omega_p & \omega_z & I_\mathrm{CP} \end{bmatrix}^{\mathrm{T}},
	\label{eq:paramvec}
\end{equation}
where $\omega_p$ is the frequency of the poles and $\omega_z$ are the frequencies of the zeros implemented
by the loop filter, from which its component values follow directly, and $I_\mathrm{CP}$ is the charge pump
current, which sets the loop gain through $K_\mathrm{PD}$. $K_\mathrm{VCO}$ and $N$ are fixed by the VCO and
the output frequency. The phase noise $\mathcal{L}_{\mathrm{out}}(f,\mathbf{x})$ from
\cref{eq:Lout} depends on $\mathbf{x}$ through the loop transfer functions. The infidelity of a pulse with
duration $\tau$ is then $\mathcal{I}(\mathbf{x},\tau) = 1 - \mathcal{F}_{\tilde{\phi}}(\mathbf{x},\tau)$,
with $\mathcal{F}_{\tilde{\phi}}$ from \cref{eq:Fphi}.

The optimal parameter vector $\mathbf{x}^\star$ is found by minimizing a loss function $\mathrm{J}$
over the feasible design space $\mathcal{D}$,
\begin{equation}
	\mathbf{x}^\star = \operatorname*{arg\,min}_{\mathbf{x} \in \mathcal{D}} \; \mathrm{J}(\mathbf{x}).
	\label{eq:optproblem_loss}
\end{equation}
$\mathcal{D}$ contains only the parameter vectors that result in a realizable and stable PLL. It is
therefore limited both by the available components and by the stability of the loop:
\begin{itemize}
	\item The component values of the loop filter and the charge pump current must lie within realizable ranges.
	\item To ensure the stability of the PLL, the phase margin must be at least $50\,^\circ$.
	\item A lower bound on the frequency of the zero must be imposed, as the minimum achievable 
		bandwidth is given by the minimum phase margin and the zero frequency. Letting the optimizer choose 
		a low zero frequency will result in a PLL with a small loop bandwidth that might not lock.
	\item If the loop filter contains an active amplifier, it too must remain stable. If an amplifier is used,
		the phase margin must remain above $60\,^\circ$.
\end{itemize}
The component ranges limit the search space of the optimizer directly, while the phase margin and zero
frequency conditions are treated as constraints, as described below.

The objective function compares the infidelity of a design with the infidelity $\bar{\mathcal{I}}_0$ of the 
classical reference design,
\begin{equation}
	\mathrm{J}(\mathbf{x}) = \log_{10}\!\left(\frac{\bar{\mathcal{I}}(\mathbf{x})}{\bar{\mathcal{I}}_0}\right).
	\label{eq:loss_total}
\end{equation}
This normalization keeps the very small infidelity from vanishing in the convergence criterion of the optimizer, 
and $\mathrm{J} = 0$ corresponds to the classical design. For a range of pulse durations $[\tau_{\min},\tau_{\max}]$, 
the infidelity of each pulse type $k$ is averaged over $M = 101$ logarithmically spaced durations,
\begin{equation}
	\bar{\mathcal{I}}_k(\mathbf{x}) = \frac{1}{M}\sum_{m=1}^{M}\mathcal{I}_k(\mathbf{x},\tau_m), \quad
	\tau_m = \tau_{\min}\left(\frac{\tau_{\max}}{\tau_{\min}}\right)^{\frac{m-1}{M-1}},
	\label{eq:loss_mean}
\end{equation}
so that every decade contributes equally. A single duration is the special case $\tau_{\min} = \tau_{\max}$. 
Since a quantum algorithm uses several pulse types, the objective is a weighted function of their infidelities,
\begin{equation}
	\bar{\mathcal{I}}(\mathbf{x}) = \sum_{k=1}^{4} p_k\,\bar{\mathcal{I}}_k(\mathbf{x}),
	\label{eq:loss_comb}
\end{equation}
where $p_k$ is the normalized probability with which the pulse shape $k$ occurs in the algorithm.

The constraints are handled with the feasibility rules of \cite{Deb1998} instead of penalty terms: a 
feasible design is preferred over an infeasible one, two feasible designs are compared by $\mathrm{J}$, 
and two infeasible designs by their constraint violation. A differential evolution \cite{DifferentialEvolution} 
with a Sobol-distributed initial population first searches the whole design space for the global 
minimum and is run with three different seeds to check its convergence. The best result is refined by 
the local optimizers sequential least squares programming (SLSQP) \cite{Kraft1988} and Powell \cite{Powell1964}, and the better of both is kept. 
Finally, the components are mapped to their closest E24 values that fulfill the constraints, and the charge pump 
current is optimized again to compensate for the rounding.

\section{Validation and Measurements}\label{sec:validation}
To validate the method, the parameters of an integer-N frequency synthesizer for trapped-ion qubits at 
12.64\,GHz are optimized, and the optimized designs are built and measured to confirm that the resulting 
systems remain stable. The optimization targets different Rabi frequencies, which depend on the setup of 
the quantum computer \cite{MicrowaveQC}. Where the Rabi frequency varies between experiments, an optimization 
over a range of pulse durations is more suitable. When it has a fixed Rabi frequency, an optimization 
for this exact value is useful.

\subsection{Setup}\label{sec:setup}

\begin{figure*}[t!]
	\centering
	\includesvg[width=\linewidth]{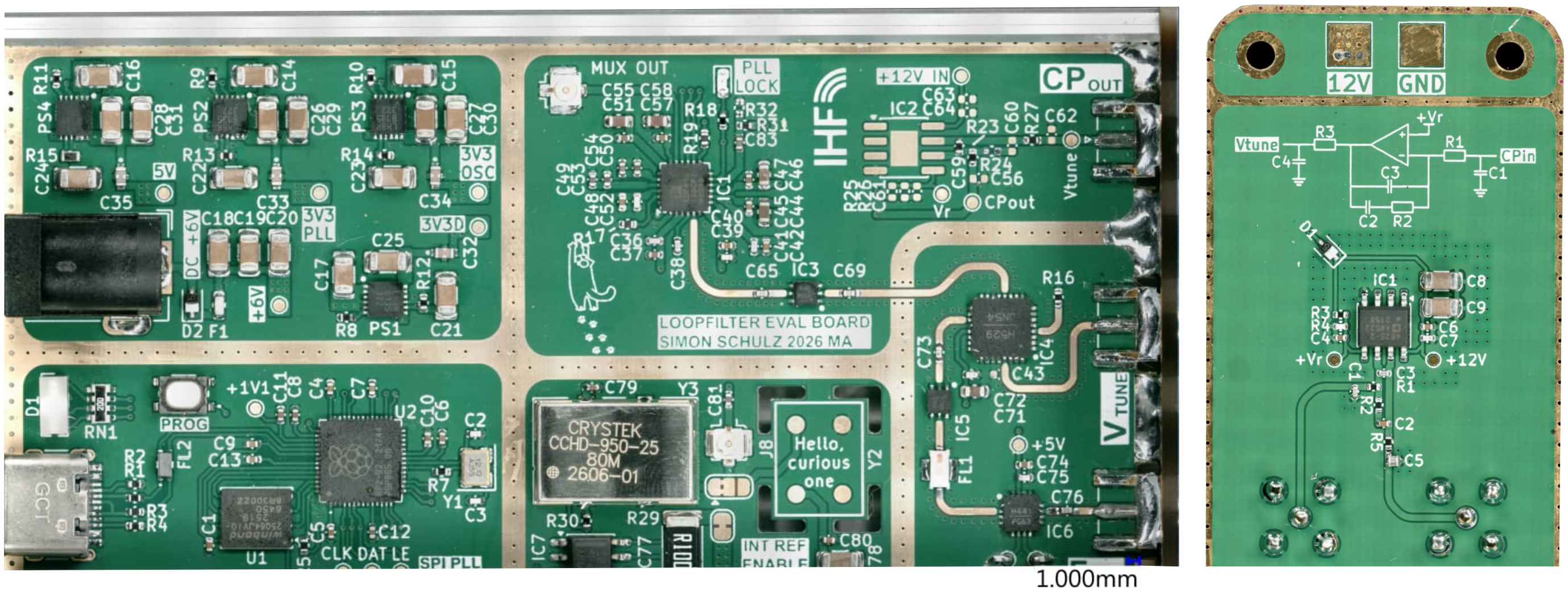}
	\caption{Hardware of the test bed. (a) Main PCB of the integer-N synthesizer with the PLL chip, the VCO 
		and its output stage, the 80\,MHz reference oscillator, a microcontroller for configuring the PLL, 
		and low-noise voltage regulators. The charge pump output $\mathrm{CP_{out}}$ and the tuning input 
		$V_\mathrm{tune}$ connect to the external loop filter. (b) Interchangeable loop filter module with 
		the active integrator and the output RC stage. One module was built for each optimized case and 
		for the classical design.}
	\label{fig:PCB}
\end{figure*}

To validate that the optimized parameters yield a realizable and stable LO, an integer-N frequency 
synthesizer was developed, shown in \cref{fig:PCB}(a). It consists of a VCO (Analog Devices HMC529LP5), 
a reference oscillator (Crystek CCHD-950) with 80\,MHz, and a PLL (Analog Devices ADF41510) with integrated 
phase detector and charge pump. The loop filter is implemented externally and connected via SMA connectors, shown in \cref{fig:PCB}(b), 
so that different loop filters can be evaluated on the same board. The charge pump output is connected to the $\mathrm{CP_{in}}$ port of the loop filter, and the 
filtered tuning voltage $V_\mathrm{tune}$ is fed to the VCO. All loop filters use the active integrator 
topology shown in \cref{fig:PCB}(b), with an additional RC stage at the output. They differ only in 
the values of their passive components. One loop filter was manufactured for each optimized case (pulse 
shape and range), as well as for the classical design. The measurements were performed with a spectrum 
analyzer (Rohde \& Schwarz FSUP) in phase noise mode.

The transfer functions and noise contributions of all components were taken from the datasheets or calculated 
from the component values, and were included in the phase noise model \cref{eq:Lout} that is used for the 
optimization. The PLL parameters are optimized within the limits given by the components. The parameter vector 
$\mathbf{x}$ is optimized by minimizing the loss function \cref{eq:loss_total} with the algorithm described 
in \cref{sec:optimization}. The classical design is only used to normalize the infidelity, and the constraints 
ensure that the poles, the zero, and the phase margin remain in a stable and realizable range.

The method is demonstrated on an integer-N frequency synthesizer for three cases: a point optimization for a 
single pulse duration for a $\pi$-pulse of 5\,\textmu s, and two range optimizations, one over a single decade (1 to 10\,\textmu s) 
and one over three decades (100\,ns to 100\,\textmu s). The 1 to 10\,\textmu s range is typical for trapped-ion 
qubits \cite{MicrowaveQC}.

\subsection{Single Pulse Shape Filters}
\begin{figure}[t!]
	\centering
	\includesvg[width=\linewidth]{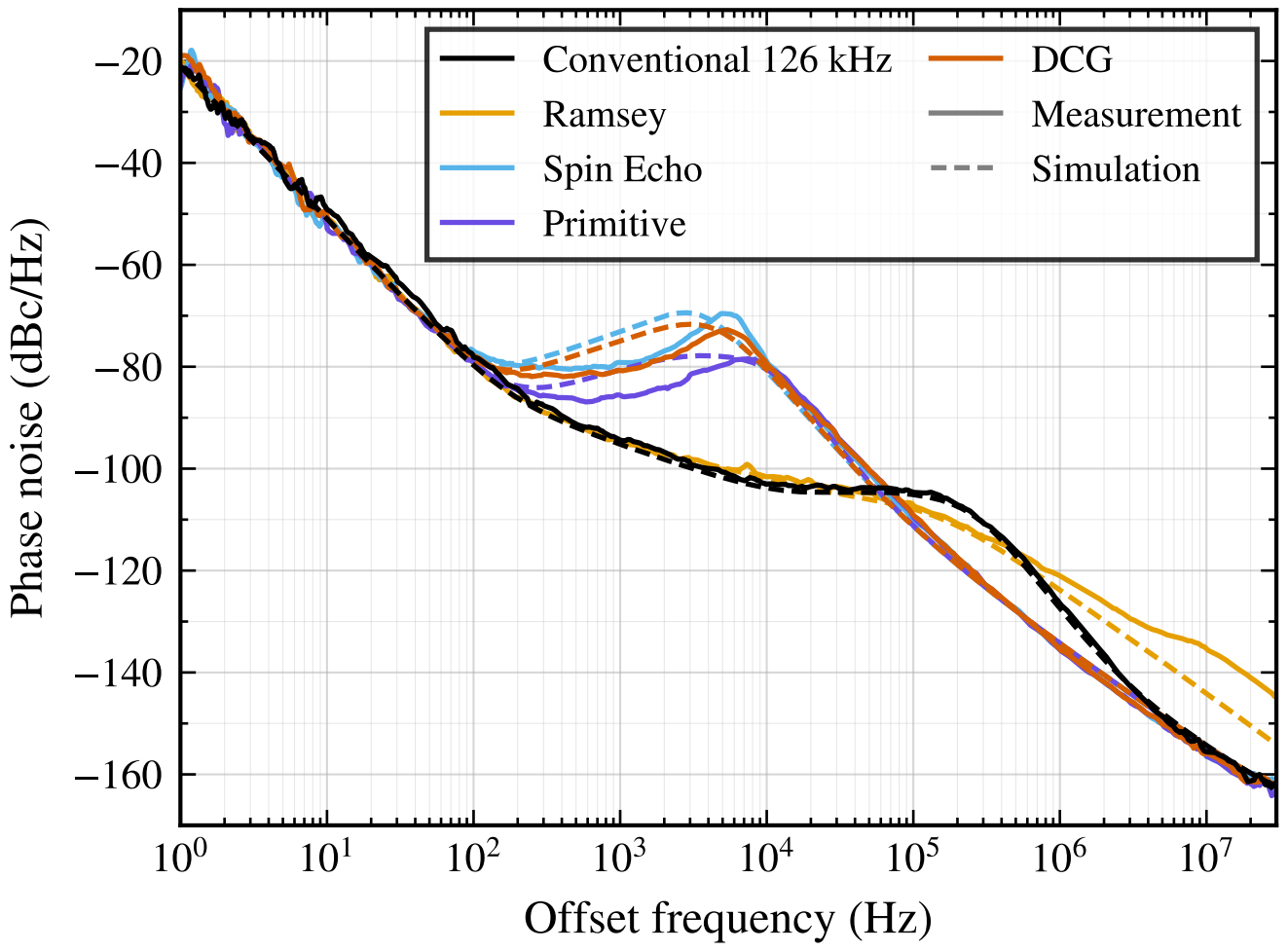}
	\caption{Measured (solid) and simulated (dashed) phase noise of the filters optimized for each pulse shape 
			over 1 to 10\,\textmu s and of the conventional design with a loop bandwidth of 126\,kHz.}
	\label{fig:pn}
\end{figure}

In this section, one loop filter is designed per pulse shape and optimization case (\cref{sec:setup}), and no compromise 
between pulse shapes is made. \Cref{tab:single} lists the loop bandwidth and the infidelity before and after the optimization
for all filters, calculated from the simulated and measured phase noise rather than measured on qubits.
As an example, \cref{fig:pn} shows the simulated and measured phase noise of the classical design and of the filters optimized for 1 to 10\,\textmu s. For low frequency offsets, the phase noise corresponds to the reference noise multiplied 
by $N$, while the VCO noise dominates at high offsets. The transition between both regions is set by the loop 
filter and thus by the loop bandwidth. The filters for the spin echo, primitive, and DCG pulses reduce the loop 
bandwidth to 4 to 9\,kHz, which raises the in-band noise but lowers the phase noise between about 20\,kHz and 
1\,MHz. The Ramsey pulse optimized filter keeps a loop bandwidth similar to the classical design (149 and 126\,kHz in simulation), 
but avoids its noise peaking with a phase margin of $89\,^\circ$ instead of $59\,^\circ$. The simulation and 
the measurement agree well, showing that the phase noise model is valid. Two deviations remain: the measured 
in-band peak of the low-bandwidth filters is narrower and slightly higher in frequency, because the voltage 
derating of their large multilayer ceramic capacitors lowers the capacitance, and the Ramsey loop filter shows 
excess noise above 1\,MHz, because the phase of the operational amplifier stage drops steeply just above its 
unity-gain frequency of about 10\,MHz while the post-filter pole lies too high to attenuate this noise.

\begin{table*}[t]
	\centering
	\caption{Loop bandwidth of the optimized single filters and infidelity of the classical design (\textup{126\,kHz}) and the optimized filters, calculated from the simulated (sim.) and the measured (meas.) phase noise and averaged over the optimization range (\textup{5\,\textmu s}: value at this duration)}
	\label{tab:single}
	\footnotesize
	\begin{tabular}{llcccccc}
		\toprule[\arrayrulewidth]
		& & & \multicolumn{2}{c}{$\mathcal{I}$ classical} & \multicolumn{2}{c}{$\mathcal{I}$ optimized} & Improvement \\
		\cmidrule(lr){4-5} \cmidrule(lr){6-7}
		Range & Pulse & Loop bandwidth & Sim. & Meas. & Sim. & Meas. & Sim./Meas. \\
		\hline
		5\,\textmu s              & Ramsey    & 175.7\,kHz  & $8.57\cdot10^{-6}$ & $9.91\cdot10^{-6}$ & $5.28\cdot10^{-6}$ & $6.94\cdot10^{-6}$ & 38\,\%/30\,\% \\
		& Spin Echo & 4.8\,kHz    & $2.43\cdot10^{-5}$ & $2.77\cdot10^{-5}$ & $3.15\cdot10^{-6}$ & $4.62\cdot10^{-6}$ & 87\,\%/83\,\% \\
		& Primitive & 9.9\,kHz    & $1.71\cdot10^{-5}$ & $1.98\cdot10^{-5}$ & $6.59\cdot10^{-6}$ & $9.32\cdot10^{-6}$ & 61\,\%/53\,\% \\
		& DCG       & 4.4\,kHz    & $3.28\cdot10^{-5}$ & $3.60\cdot10^{-5}$ & $2.39\cdot10^{-6}$ & $2.95\cdot10^{-6}$ & 93\,\%/92\,\% \\
		\hline
		1 to 10\,\textmu s        & Ramsey    & 148.6\,kHz  & $7.75\cdot10^{-6}$ & $8.90\cdot10^{-6}$ & $4.69\cdot10^{-6}$ & $6.38\cdot10^{-6}$ & 39\,\%/28\,\% \\
		& Spin Echo & 4.4\,kHz    & $1.66\cdot10^{-5}$ & $1.90\cdot10^{-5}$ & $2.67\cdot10^{-6}$ & $3.57\cdot10^{-6}$ & 84\,\%/81\,\% \\
		& Primitive & 8.6\,kHz    & $1.27\cdot10^{-5}$ & $1.46\cdot10^{-5}$ & $5.46\cdot10^{-6}$ & $7.59\cdot10^{-6}$ & 57\,\%/48\,\% \\
		& DCG       & 4.7\,kHz    & $2.08\cdot10^{-5}$ & $2.37\cdot10^{-5}$ & $1.96\cdot10^{-6}$ & $2.53\cdot10^{-6}$ & 91\,\%/89\,\% \\
		\hline
		100\,ns to 100\,\textmu s & Ramsey    & 162.1\,kHz  & $5.93\cdot10^{-6}$ & $6.86\cdot10^{-6}$ & $4.07\cdot10^{-6}$ & $5.90\cdot10^{-6}$ & 31\,\%/14\,\% \\
		& Spin Echo & 149.0\,kHz  & $1.43\cdot10^{-5}$ & $1.65\cdot10^{-5}$ & $9.75\cdot10^{-6}$ & $1.37\cdot10^{-5}$ & 32\,\%/17\,\% \\
		& Primitive & 162.1\,kHz  & $8.45\cdot10^{-6}$ & $9.79\cdot10^{-6}$ & $5.72\cdot10^{-6}$ & $8.18\cdot10^{-6}$ & 32\,\%/16\,\% \\
		& DCG       & 162.1\,kHz  & $1.78\cdot10^{-5}$ & $2.07\cdot10^{-5}$ & $1.16\cdot10^{-5}$ & $1.66\cdot10^{-5}$ & 35\,\%/20\,\% \\
		\hline
	\end{tabular}
\end{table*}

\begin{table*}[t]
	\centering
	\caption{Loop bandwidth of the combined filters and mixed infidelity of the classical design (\textup{126\,kHz}) and the combined filters, calculated from the simulated (sim.) and the measured (meas.) phase noise and averaged over the optimization range (\textup{5\,\textmu s}: value at this duration). Both pulses of a combination are weighted with \textup{50\,\%}}
	\label{tab:combined}
	\footnotesize
	\begin{tabular}{llcccccc}
		\toprule[\arrayrulewidth]
		& & & \multicolumn{2}{c}{$\mathcal{I}$ classical} & \multicolumn{2}{c}{$\mathcal{I}$ optimized} & Improvement \\
		\cmidrule(lr){4-5} \cmidrule(lr){6-7}
		Range & Pulses & Loop bandwidth & Sim. & Meas. & Sim. & Meas. & Sim./Meas. \\
		\hline
		5\,\textmu s              & Ramsey + Primitive & 175.7\,kHz  & $1.29\cdot10^{-5}$ & $1.49\cdot10^{-5}$ & $6.98\cdot10^{-6}$ & $9.12\cdot10^{-6}$ & 46\,\%/39\,\% \\
		& Spin Echo + DCG    & 5.2\,kHz    & $2.86\cdot10^{-5}$ & $3.19\cdot10^{-5}$ & $2.77\cdot10^{-6}$ & $3.56\cdot10^{-6}$ & 90\,\%/89\,\% \\
		\hline
		1 to 10\,\textmu s        & Ramsey + Primitive & 135.1\,kHz  & $1.02\cdot10^{-5}$ & $1.17\cdot10^{-5}$ & $5.85\cdot10^{-6}$ & $8.05\cdot10^{-6}$ & 43\,\%/31\,\% \\
		& Spin Echo + DCG    & 4.69\,kHz   & $1.87\cdot10^{-5}$ & $2.14\cdot10^{-5}$ & $2.33\cdot10^{-6}$ & $3.13\cdot10^{-6}$ & 88\,\%/85\,\% \\
		\hline
		100\,ns to 100\,\textmu s & Ramsey + Primitive & 162.2\,kHz  & $7.19\cdot10^{-6}$ & $8.33\cdot10^{-6}$ & $4.83\cdot10^{-6}$ & $7.24\cdot10^{-6}$ & 33\,\%/13\,\% \\
		& Spin Echo + DCG    & 162.2\,kHz  & $1.61\cdot10^{-5}$ & $1.86\cdot10^{-5}$ & $1.06\cdot10^{-5}$ & $1.60\cdot10^{-5}$ & 34\,\%/14\,\% \\
		\hline
	\end{tabular}
\end{table*}

\begin{figure*}[t!]
	\centering
	\footnotesize
	\includesvg[width=\linewidth]{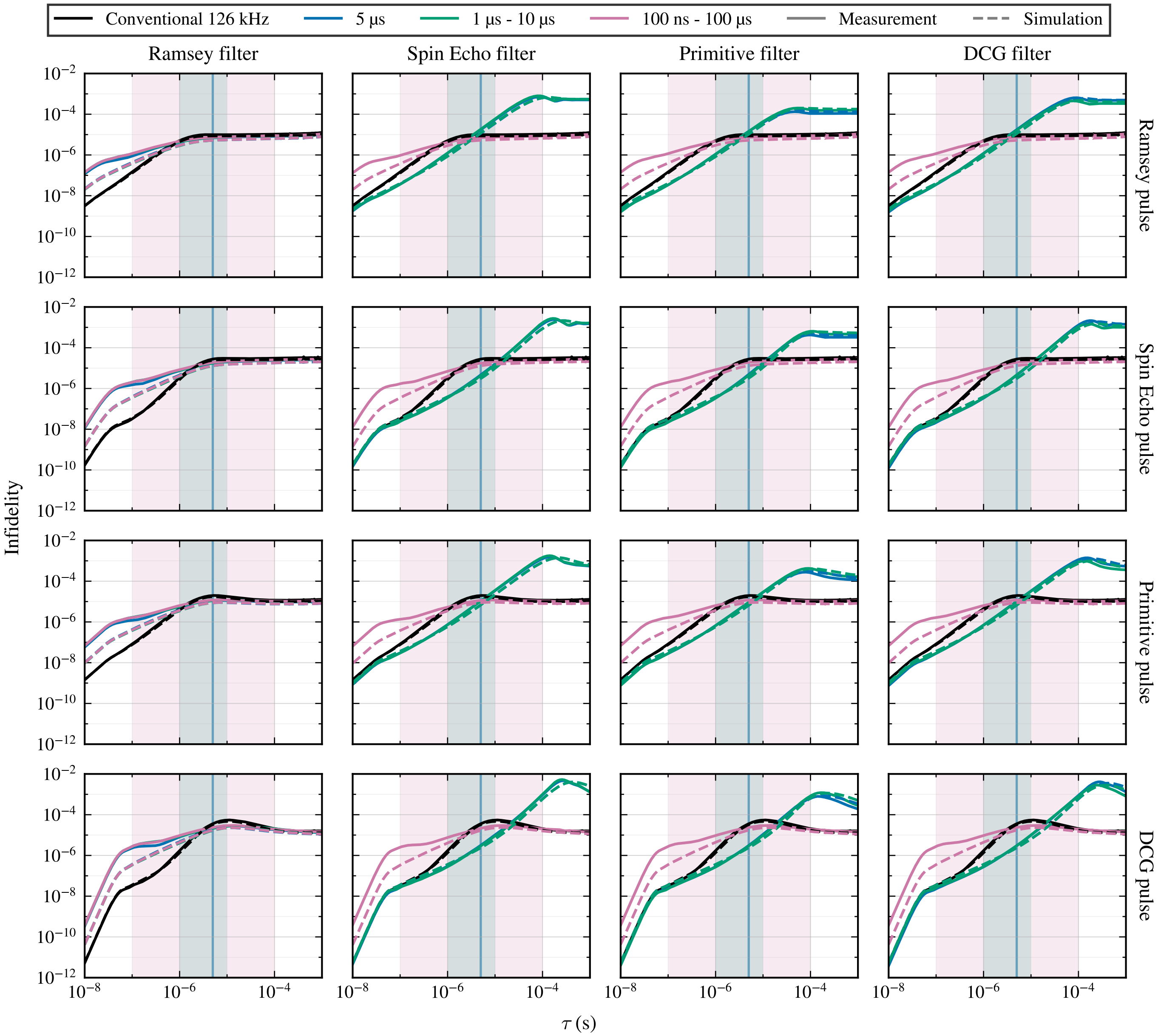}
	\caption{Infidelity of the single loop filters, calculated from the measured (solid) and the simulated (dashed) 
		phase noise. The columns show the loop filter optimized for each pulse shape, the rows the pulse shape 
		it is evaluated with, so the diagonal holds the optimized cases. The color marks the optimization 
		range, which is shaded in the same color (5\,\textmu s: vertical line). Black: conventional design 
		with a loop bandwidth of 126\,kHz. For 100\,ns to 100\,\textmu s, the Ramsey, primitive, and DCG 
		optimizations converged to the same filter.}
	\label{fig:einzeln_meas}
	\vspace{-5mm}
\end{figure*}

In a practical system, the loop filter is fixed in hardware, while a quantum algorithm applies different pulse types, and switching between loop filters would require the PLL to relock. It is therefore relevant how a design optimized for one pulse shape performs for the others. \Cref{fig:einzeln_meas} shows the infidelity for all combinations of loop-filter design (columns) and pulse shape (rows). It is calculated with \cref{eq:Fphi} from the phase noise of each filter, shown in \cref{fig:pn}, and evaluated for every pulse duration $\tau$. The diagonal marks the pulse shape for which a filter was optimized, and the optimized pulse duration range is highlighted in the same color as the corresponding plot line. 
The infidelities predicted from the measured and the simulated phase noise show a small offset, which 
results from the residual deviation between both phase noise curves. This deviation depends on the qubit 
filter, which weights the error differently on the higher frequencies. 

For every pulse shape, the optimized filters achieve a lower mean infidelity than the classical design over their optimized ranges. This does not necessarily hold at every single pulse duration, in particular for the range from 100\,ns to 100\,\textmu s and in a small region for the primitive pulse.
The narrower the optimization range, the more the filter is tailored to it, at the cost of a higher infidelity at other pulse durations and for other pulse shapes. The pulse shapes show the following individual behavior:
\begin{itemize}
	\item {Ramsey:} All optimized filters achieve a lower mean infidelity than the classical design, but 
		there is no significant difference between the individual optimization ranges.
	\item {Spin echo:} The filter optimized over three decades differs significantly from the other 
		filters. Its infidelity is higher in the range for which the other filters were closely optimized, 
		but it achieves an improved fidelity for the lower Rabi frequency range.
	\item {Primitive and DCG:} Both pulse shapes show the same behavior as the spin echo pulse.
\end{itemize}
As shown in \cref{tab:single}, the optimized filters reduce the infidelity compared to the classical design
by 31 to 93\,\% based on the simulated and by 14 to 92\,\% based on the measured phase noise. The largest 
reductions are reached for the spin echo and DCG pulses in the point and single-decade optimizations,
the smallest for the optimization over three decades.

The improvement is limited by the constraints of \cref{sec:optimization}: the zero of all optimized filters lies at
its lower bound of 2\,kHz, the low-bandwidth filters reach the minimum phase margin of $50\,^\circ$, and the
high-bandwidth filters use the maximum charge pump current of 7.2\,mA. A lower zero bound, a lower phase margin, or a higher charge pump current could reduce the infidelity further, at the cost of lock time and stability.

\subsection{Filters for Combined Pulses}
The considered pulse shapes can be grouped into simple pulses (Ramsey and primitive) and advanced pulses 
(spin echo and DCG), where each group contains one identity and one drive pulse. In real applications, a 
quantum algorithm consists of both identity and drive operations. Switching between individually optimized
filters is impractical, as the PLL has to relock each time, which takes 1 to 60\,ms for the optimized filters
or about 0.1\,ms for the classical design. The combined loss function \cref{eq:loss_comb} 
is used, which weights the infidelities of the identity and the drive pulse with 50\,\% each, 
assuming an equal distribution of identity and drive times. The combined filters are optimized for the same 
cases as the single filters (\cref{sec:setup}), and their loop bandwidths and simulated and measured mixed 
infidelities are listed in \cref{tab:combined}.

\begin{figure}[t!]
	\centering
	\footnotesize
	\includesvg[width=\linewidth]{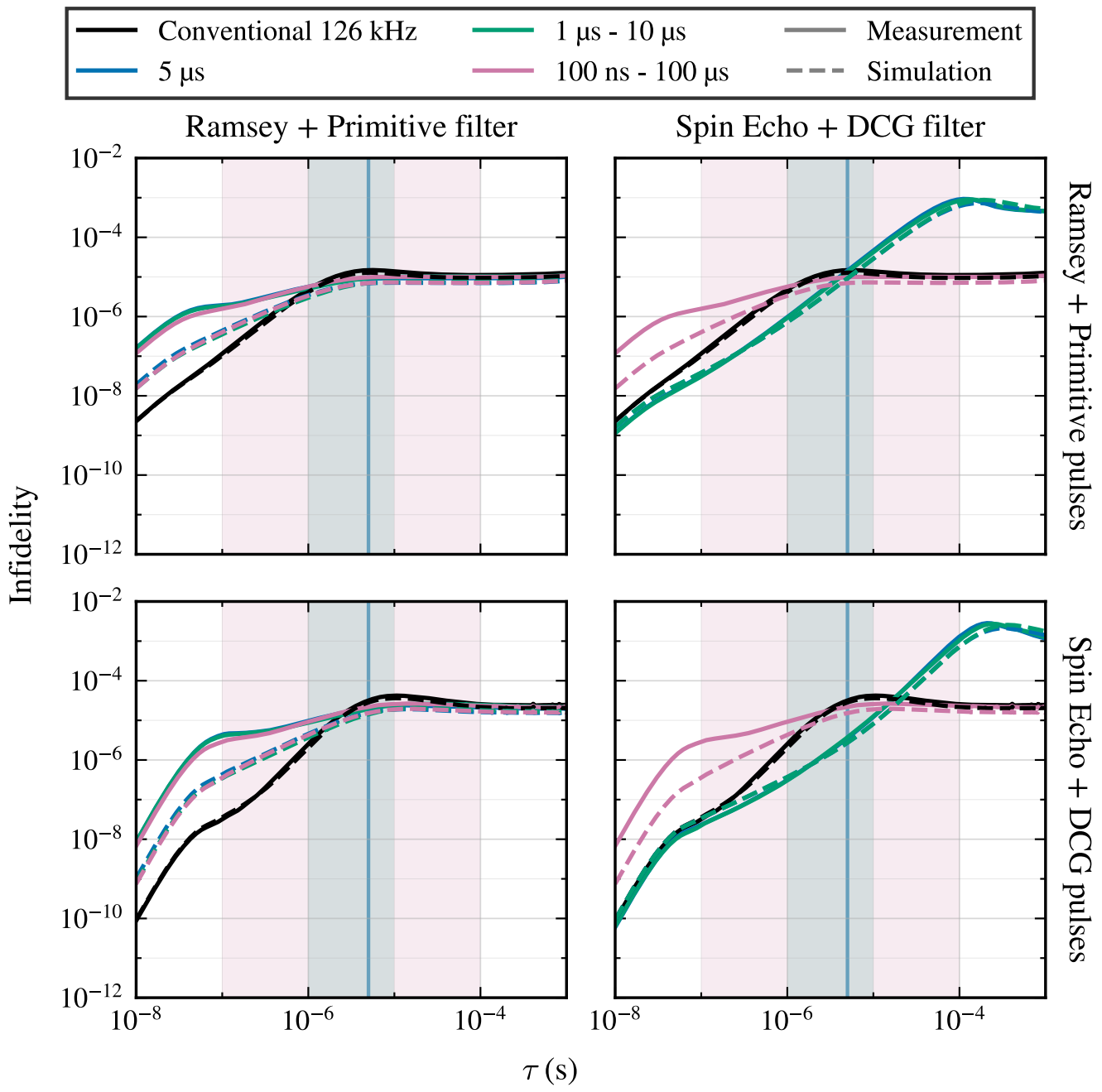}
	\caption{Infidelities of the combined loop filters for the simple (Ramsey + primitive) and the advanced (spin echo + DCG) pulses, each pulse weighted with 50\,\%, calculated from the measured (solid) and the simulated (dashed) phase noise. Columns, rows, colors, and the black reference as in \cref{fig:einzeln_meas}. For 100\,ns to 100\,\textmu s, both combinations converged to the same filter.}
	\label{fig:comb_meas}
	\vspace{-5mm}
\end{figure}

\Cref{fig:comb_meas} shows the infidelity of the combined filters for both pulse shapes of the respective 
group, predicted from the simulated and the measured phase noise. As for the single filters, the combined filters achieve a lower mean infidelity than the classical design over their optimized ranges, although not necessarily at every single pulse duration. The filter optimized over three decades shows the same trade-off: compared to the narrower optimizations, its infidelity is higher for short pulses but lower for longer ones. The simple sequences are dominated by the Ramsey optimum, which limits the
improvement, and no significant difference between the optimization ranges is found. Nevertheless, the
infidelity is still reduced by up to a factor of almost two. The advanced pulses behave similarly to the
single pulses, with an infidelity reduction of about a decade.

As shown in \cref{tab:combined}, the combined filters reduce the mixed infidelity compared to the classical
design by 33 to 90\,\% based on the simulated and by 13 to 89\,\% based on the measured phase noise. The
advanced pulses benefit most, with 85 to 90\,\% for the point and single-decade optimizations, which is close
to the individually optimized spin echo and DCG filters. For the simple pulses, the reduction is limited to
31 to 46\,\%, and over three decades it drops to 13 to 34\,\% for both groups.

\section{Conclusion}\label{sec:conclusion}
This paper introduced a novel optimization technique for local oscillators in quantum computer control chains, which maximizes the qubit fidelity by shaping the phase noise of a PLL. Instead of minimizing the overall phase noise, the objective function is weighted by the qubit filter function of the respective pulse shape, so that the phase noise components relevant for the qubit are weighted more strongly. The method was applied as a point optimization for a single pulse duration and as a range optimization over several pulse durations. The resulting phase noise is less favorable from a classical microwave engineering perspective, but predicts a lower infidelity.

Since quantum algorithms consist of both drive and identity operations, combined loss functions were additionally investigated. For this, the drive and identity pulses were grouped by their complexity into simple and advanced pulses. The simple pulses show only a limited improvement, with a mixed infidelity reduced by less than a factor of two, whereas the advanced pulses benefit considerably, with a reduction of up to about a decade. For the advanced pulses, one combined filter serves both operations almost as well as two individually optimized filters. It is also the better choice on average than using a filter optimized for only one of the two pulses.

The realizability of the optimized parameters was validated by measurements of an adaptable integer-N synthesizer, which confirm the phase noise model and the stability of the designed PLLs. Although the method was demonstrated on integer-N synthesizers on a PCB, it can be applied to other synthesizer architectures and implementation technologies, such as integrated circuit designs.

\section*{Acknowledgments}
Claude (Anthropic) assisted with the code, figures, and text of this article. The authors reviewed all AI-assisted content and take full responsibility for it.

\bibliographystyle{IEEEtran}
\bstctlcite{IEEEexample:BSTcontrol2}
\bibliography{MyBib,BSTcontrol.bib}

\end{document}